\documentclass[11pt,letterpaper]{article}

\usepackage[T1]{fontenc}
\usepackage[utf8]{inputenc}
\usepackage{lmodern}          
\usepackage[margin=1in]{geometry}
\usepackage{authblk}
\usepackage{parskip} 

\usepackage{amsmath}
\usepackage{amssymb}

\usepackage{graphicx}
\usepackage{booktabs}
\usepackage{caption}
\usepackage{subcaption}

\usepackage{url}
\usepackage{microtype}
\usepackage[noadjust]{cite}   

\graphicspath{{figures/}}

\usepackage[breaklinks,colorlinks,allcolors=blue]{hyperref}

\title{\Large\bfseries Workload-Dependent Latency Benefits of Heterogeneous E/PD Disaggregation in Dynamo for Multimodal Inference}

\author{Daniel Socek}
\author{Sergey Plotnikov}
\author{Pallavi Jaini}
\author{Brian Liu}

\affil{Intel Corporation, 2200 Mission College Blvd., Santa Clara, CA 95054-1549, USA}
\affil{\texttt{\{daniel.socek, sergey.plotnikov, pallavi.jaini, brian.liu\}@intel.com}}

\date{}

\begin{document}
	\maketitle

	\begin{abstract}
		We propose an encoder/prefill-decode (E/PD) disaggregation strategy for
		multimodal vision-language model inference within the NVIDIA Dynamo framework.
		While recent research and industry deployments have explored disaggregated
		serving, the workload-dependent conditions under which heterogeneous
		multimodal disaggregation is beneficial remain insufficiently characterized.
		We analyze the end-to-end control and data flow of E/PD serving, quantify the
		overhead of visual embedding transfer across TCP and RDMA backends, and study
		how time-to-first-token (TTFT) behaves under light, moderate, and heavy
		workloads. Our results show that E/PD disaggregation does not primarily reduce
		TTFT under light load, but significantly improves scalability by delaying the
		onset of queue-driven latency growth, enabling cost-efficient heterogeneous
		deployments that place vision encoding on lower-cost accelerators.
	\end{abstract}
	
	\section{Introduction}
	\label{sec:intro}
	
\begin{figure}[t]
		\centering
		\includegraphics[width=0.85\linewidth]{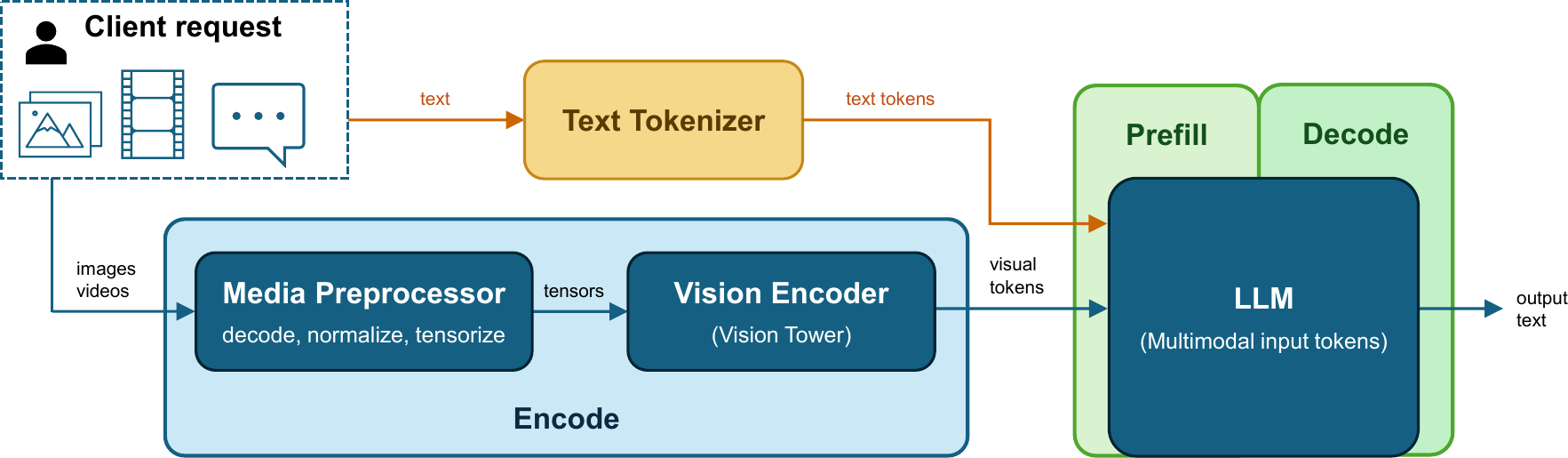}
		\caption{\textbf{Multimodal LLM inference stages.} Visual inputs are processed during the Encode stage, followed by multimodal LLM Prefill and Decode stages.}
		\label{fig:mmpipe}
	\end{figure}

	The rapid adoption of Multimodal Large Language Models (Multimodal LLMs) has
	created growing demand for efficient inference while maintaining low latency.
	As workloads evolve from single images to image-dense and video inputs,
	multimodal LLM inference can be decomposed into three main stages
	(see Fig.~\ref{fig:mmpipe}), each with distinct compute, memory, and
	communication characteristics:
	
	\begin{enumerate}
		
		\item \emph{Encode (E):} A modality-specific encoder transforms raw inputs into
		embedding vectors. For images and video, this is typically a Vision Transformer
		(ViT). These encoders are substantially smaller than the language-model backbone
		and can run efficiently on lower-cost accelerators, but remain too
		compute-intensive for typical edge-class CPUs at serving latency targets.
		
		\item \emph{Prefill (P):} The language model processes the full prompt in a forward
		pass, constructing the key-value (KV) cache. This stage is both compute- and
		memory-intensive, as it requires full attention over the entire prompt and
		dominates the initial latency.
		
		\item \emph{Decode (D):} Tokens are generated iteratively using the KV cache.
		Each step performs a forward pass over a single token, making this
		stage primarily memory-bandwidth-bound and sensitive to KV cache access patterns.
		
	\end{enumerate}
	
	\section{Related Work}
	\label{sec:related}
	
	Recent work has shown that routing the prefill and decode phases to dedicated
	hardware pools can substantially improve serving efficiency.
	Prefill/decode (P/D) disaggregation separates the compute-heavy prefill phase
	from the memory-bandwidth-sensitive decode phase, enabling
	each stage to be provisioned and scheduled
	independently~\cite{patel2024splitwise,zhong2024distserve}. This idea has
	recently been extended to multimodal serving through encoder/prefill/decode
	(E/P/D) disaggregation~\cite{singh2025epd,bai2026epdserve}.

	Open-source serving systems such as vLLM and SGLang have begun incorporating
	support for encoder disaggregation~\cite{vllm2025epd,lmsys2026epd}, reflecting
	growing practical interest in decoupling visual encoding from language-model
	execution.
	
	Although prior work has demonstrated the benefits of E/P/D disaggregation, most
	studies focus on end-to-end performance metrics without deeply analyzing the
	system-level mechanisms that drive performance, or the workload conditions under
	which disaggregation helps.
	
	In this paper, we extend E/PD disaggregation within Dynamo using the vLLM
	backend to a heterogeneous setting, where cost-effective GPUs are used for
	E-workers that execute only the encoding stage, while high-performance GPUs run
	the prefill and decode stages.
	
	\section{Multimodal Architecture in Dynamo}
	\label{sec:architecture}
	NVIDIA Dynamo implements multimodal inference as a collection of loosely coupled
	services designed for scalable model serving~\cite{nvidia2025dynamo}. It acts as
	an orchestration and scheduling framework composed of the following components:
	
	\begin{itemize}
		\item \textbf{Frontend router.} Accepts HTTP/gRPC requests, performs text
		tokenization, and dispatches tokenized inputs and media data to workers. The
		router supports multiple load-balancing strategies.
		
		\item \textbf{E-worker.} Runs the modality encoder on a dedicated accelerator.
		Upon receiving image URLs (e.g., links or base64 data) from the PD-worker, it
		fetches the images, does media preprocessing, runs the vision encoder, and
		returns the resulting embeddings.
		
		\item \textbf{PD-worker.} A deployment-level label for a worker that runs both
		the prefill and decode phases. In the E/PD topology studied here, embeddings
		produced by the E-worker are made available to the PD-worker, which fuses them
		with the prompt tokens and runs prefill and decode.
		
		The PD-worker partitions the media items of each multimodal request into encoder
		batches and dispatches them to the E-worker pool using round-robin scheduling
		(in Dynamo 1.0.0). For request $i$ with $n$ media items and $N_E$ E-workers,
		the default encoder batch size is
		\[
		B_i = \max\left(1, \left\lfloor \frac{n}{N_E} \right\rfloor \right).
		\]
		Each encoder batch is assigned to E-worker $e = c \bmod N_E$,
		where $c$ is the PD-worker's round-robin dispatch counter. Thus, large
		requests are split across E-workers; for example, $20$~images and four E-workers
		produce $4$~batches of $5$~images.
		
		In a fully disaggregated E/P/D topology, the PD role is split across two separate
		workers. The \emph{P-worker} orchestrates encoding offload, fuses the returned
		embeddings with the prompt tokens, and runs prefill; the \emph{D-worker} runs
		the autoregressive decode phase.
		
		\item \textbf{NIXL data-transfer layer.}  Provides kernel-bypass
		RDMA (GPUDirect / InfiniBand / RoCE) transport for moving embedding
		tensors between E-workers and PD-workers.  Two transfer modes are
		supported: \emph{NIXL write} (E-worker pushes data to the
		receiver's memory) and \emph{NIXL read} (PD-worker pulls data from
		the E-worker).  In fully disaggregated P/D topologies NIXL also
		carries KV-cache slices from prefill to decode workers.  The choice
		of transport has a measurable impact on TTFT
		(Section~\ref{sec:data_transfer}).
	\end{itemize}
	
\begin{figure}[t]
		\centering
		\includegraphics[width=0.6\linewidth]{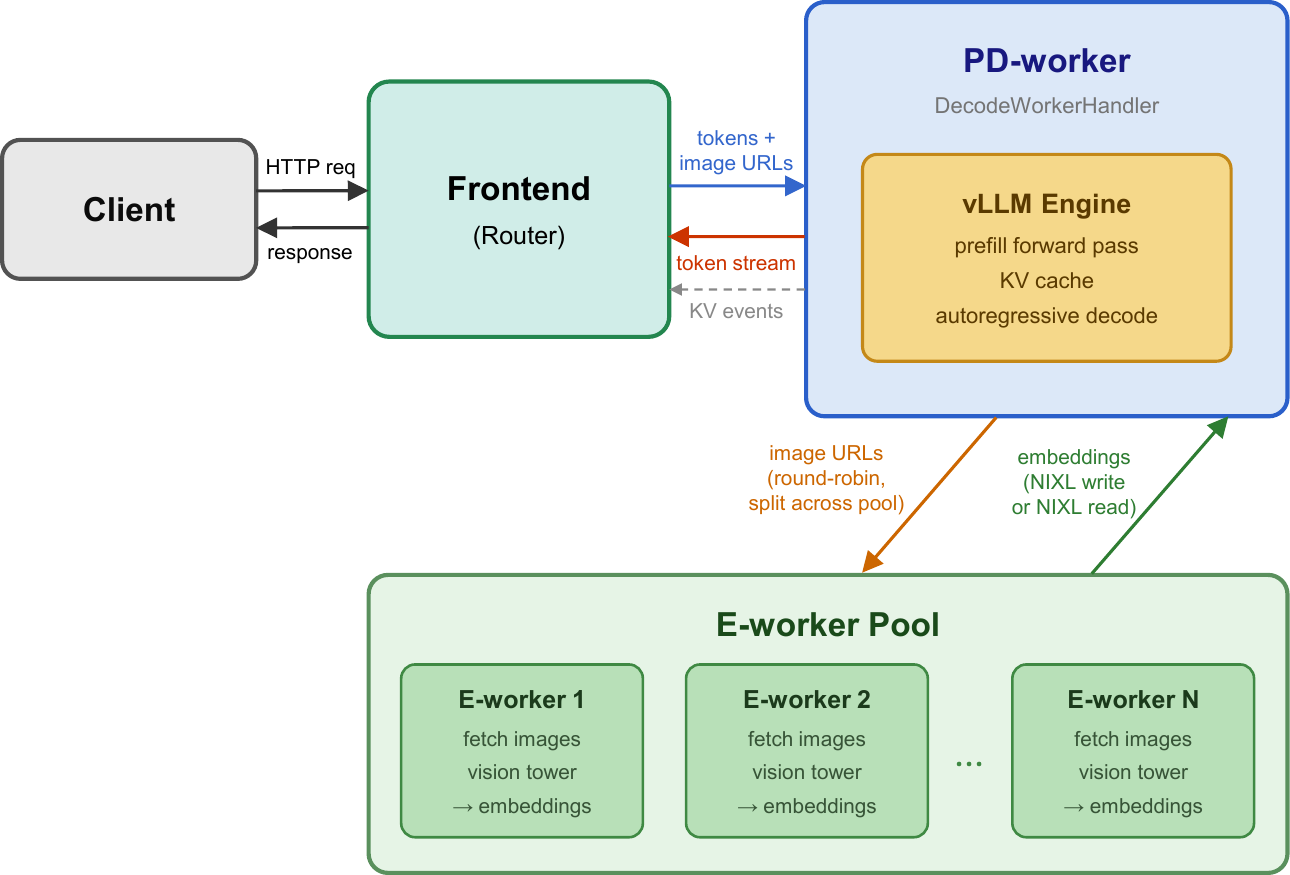}
		\caption{\textbf{E/PD disaggregated architecture in Dynamo.} The frontend router dispatches requests to the PD-worker, which offloads vision encoding to a pool of E-workers. Image URLs are transmitted to E-workers, which return visual embeddings over NIXL.}
		\label{fig:arch}
	\end{figure}

	This paper focuses on the E/PD topology depicted in Fig.~\ref{fig:arch}: vision
	encoding is offloaded to cost-efficient accelerators while prefill and decode
	remain co-located on high-performance accelerators.

	\section{E/PD Control Flow}
	\label{sec:controlflow}

	We describe the end-to-end control and data flow for a single inference request
	in the E/PD setting (separate encode worker and combined prefill-decode worker).
	This flow is essential for interpreting the performance results in
	Section~\ref{sec:perf}.
	
	In our experiments, requests are issued by \texttt{vllm bench}, a benchmarking
	tool built on the vLLM framework, which sends multimodal inputs including prompt
	text, image data, and generation parameters. The frontend applies the chat
	template, tokenizes the prompt on CPU, extracts image URLs from the multimodal
	content, and dispatches the request to a PD-worker.
	
	Upon receiving the request, the PD-worker partitions the image inputs into
	encoder batches and dispatches them to E-workers using round-robin scheduling.
	In the NIXL Write RDMA configuration used here, the PD-worker pre-allocates
	destination buffers and communicates their handles to the E-workers.
	
	The Dynamo's E-worker executes image decoding and vision encoding:
	\begin{enumerate}
		\item Decodes the base64-encoded image data (on the CPU using asynchronous multi-threaded execution in our implementation) and applies model-specific image preprocessing to produce pixel tensors.
		\item Runs the vision encoder on the pixel tensors to generate visual embeddings, whose sequence length depends on the image resolution, patch size, and model-specific preprocessing.
		\item Transfers the embedding tensor directly into the destination buffer previously allocated by the PD-worker using a NIXL RDMA Write operation and notifies the PD-worker upon completion.
	\end{enumerate}
	
	After receiving the embeddings, the PD-worker constructs the multimodal input and executes inference:
	\begin{enumerate}
		\item Fuse visual embeddings with tokenized prompt inputs.
		\item Run the prefill phase to populate the KV cache.
		\item Perform autoregressive decoding in vLLM until completion.
	\end{enumerate}
	
	Generated tokens are streamed back to the client via the frontend as they become available.

	\section{Performance Analysis}
	\label{sec:perf}
	
	This section evaluates the performance characteristics of disaggregated E/PD
	serving with Dynamo. We focus on three aspects of system behavior: the overhead
	of visual embedding transfer between encode and prefill-decode workers, the
	workload-dependent behavior of time-to-first-token (TTFT), and end-to-end
	serving performance across request rates.
	
	\subsection{Embeddings Transfer}
	\label{sec:data_transfer}
	
	Visual embeddings transfer is smaller than KV-cache transfer but remains
	non-negligible for image-dense and video workloads.
	The multimodal payload can reach hundreds of MB per request, and because prefill
	cannot begin until these embeddings are available, transfer latency directly
	contributes to end-to-end latency.
	
	We evaluate a workload with 20 images at resolution $854\times480$.
	For the Qwen3-VL-32B-Instruct model used in this evaluation, each image produces
	405 visual tokens with embedding dimension 20{,}480 in BF16 precision, giving
	\begin{equation}
		405 \times 20{,}480 \times 2~\text{bytes}
		= 16.6~\text{MB}
	\end{equation}
	per image, or approximately $332$~MB per request.
	
	We compare the TCP and RDMA transfer backends in NIXL using the hardware
	configuration described in Section~\ref{sec:perf_charts}.
	In our TCP configuration, transfers are staged through host memory and the
	kernel networking stack:
	$\text{Device} \rightarrow \text{Host} \rightarrow \text{Kernel} \rightarrow \text{NIC}
	\rightarrow \text{Kernel} \rightarrow \text{Host} \rightarrow \text{Device}$.
	
	RDMA provides kernel-bypass communication over registered memory
	regions~\cite{kalia2016design}. In our setup, we use RDMA-backed NIXL to
	transfer embeddings from XPU memory to CUDA GPU memory using registered device
	buffers, avoiding expensive CPU memcpy operations through host memory.
	
	We evaluate both NIXL transfer primitives.
	With NIXL Write, the PD-worker pre-allocates and exposes destination buffers, and
	the E-worker pushes embeddings into those buffers once encoding completes. With
	NIXL Read, the E-worker exposes the produced embedding buffer, and the PD-worker
	initiates an on-demand pull into its local memory. Thus, write-based transfer
	shifts buffer provisioning to the receiver ahead of time, whereas read-based
	transfer gives the receiver control over when data is fetched.
	
	We measure median transfer latency over 32 requests, with request arrivals
	generated by a Poisson process at an average rate of 2.0 requests per second
	(RPS). Each request transfers approximately 332~MB.
	
	\begin{table}[t]
		\centering
		\caption{Median embedding transfer latency and throughput for a 332 MB payload.}
		\label{tab:transfer_results}
		\resizebox{0.7\linewidth}{!}{%
			\begin{tabular}{lccc}
				\toprule
				\textbf{Transport} & \textbf{Primitive} & \textbf{Latency (ms)} & \textbf{Throughput (GB/s)} \\
				\midrule
				TCP  & NIXL Read  & $479$ & $0.7$ \\
				TCP  & NIXL Write & $323$ & $1$ \\
				RDMA & NIXL Read  & $80$  & $4$ \\
				RDMA & NIXL Write & $22$  & $15$ \\
				\bottomrule
		\end{tabular}}%
	\end{table}
	
	Table~\ref{tab:transfer_results} shows that RDMA achieves substantially lower
	transfer latency than TCP. The TCP based transfer is dominated by host staging and
	kernel-mediated data movement, reaching only 0.7~GB/s for
	NIXL Read and 1~GB/s for NIXL Write. RDMA improves
	throughput to 4~GB/s and 15~GB/s, respectively.
	
	In this NIXL transfer benchmark, NIXL Write provides lower raw
	embedding-transfer latency than NIXL Read. While
	NIXL Write requires the PD-worker to provision destination buffers
	ahead of time, introducing additional memory-management complexity in the
	serving pipeline, our end-to-end experiments also showed better overall TTFT
	behavior with the NIXL Write path. We therefore use RDMA-backed
	NIXL Write for the full serving performance experiments in
	Section~\ref{sec:perf}.
	
	\subsection{Workload-Dependent Latency in E/PD}
	\label{sec:ttft}
	
	Time to First Token (TTFT) is an important metric for interactive LLM serving
	and the focal point of this paper. It measures the elapsed time from request
	submission to the delivery of the first generated token.

	\begin{figure}[t]
		\centering
		\begin{subfigure}[t]{\textwidth}
			\centering
			\includegraphics[width=0.85\textwidth]{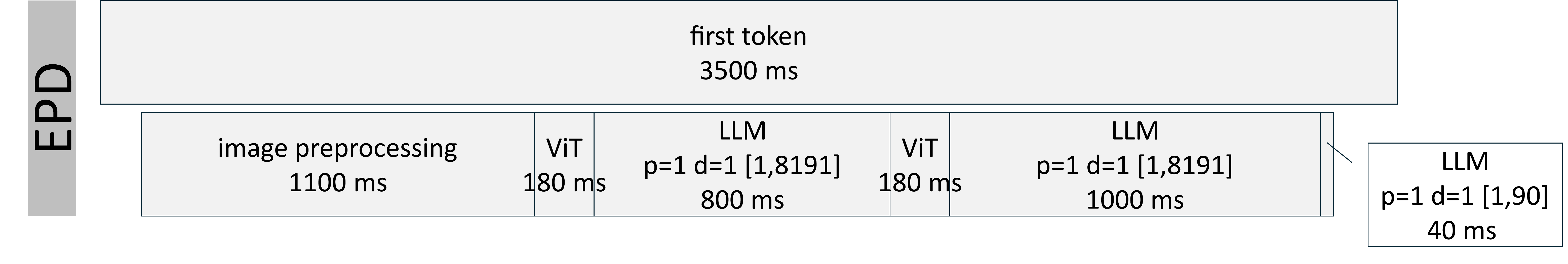}
			\caption{Aggregated case, EPD worker.}
			\label{fig:light_a}
		\end{subfigure}

		\vspace{0.5em}

		\begin{subfigure}[t]{\textwidth}
			\centering
			\includegraphics[width=0.85\textwidth]{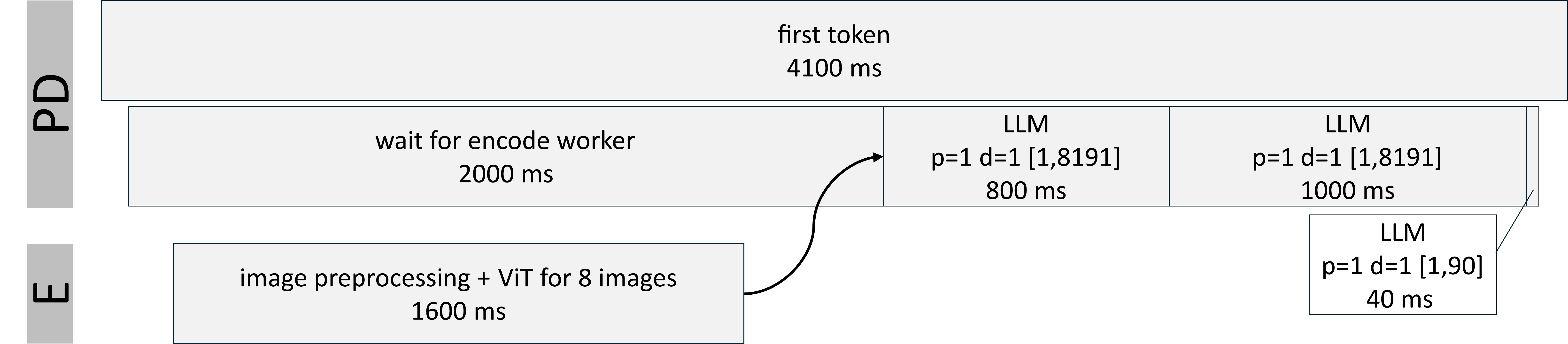}
			\caption{Disaggregated case, E and PD workers.}
			\label{fig:light_b}
		\end{subfigure}

		\caption{\textbf{Traces for aggregated EPD and disaggregated E/PD cases under light workload.}
			The figure shows the critical path to the first generated token. Event annotations are interpreted as follows:
			\emph{first token} denotes computation of the first output token on the EPD or PD worker;
			\emph{image preprocessing} denotes model-specific preprocessing, including image decoding, resizing, and normalization;
			\emph{ViT} denotes vision encoder execution;
			\emph{LLM} denotes language-model prefill and decode execution;
			\texttt{p=1,d=1} denotes the number of active prefill and decode requests in the current iteration;
			ranges such as \texttt{[1,8191]} denote per-request token counts within the batch;
			durations like 180\,ms denote wall-clock execution time; and
			\emph{wait for encode worker} denotes the time spent waiting for visual embeddings, including communication overhead.
		}
		\label{fig:light-workload-comparison}
	\end{figure}

	\paragraph{Light workload.} This is the case where request processing time is
	comparable to the time interval between request submissions. Only a few requests
	are processed in the system concurrently.

	We compare the aggregated and disaggregated cases. The aggregated case runs an
	EPD worker on a high-end GPU, while the disaggregated case runs an E worker and a
	PD worker on two high-end GPUs of the same type.

	In Fig.~\ref{fig:light-workload-comparison}, traces for one of the requests in
	the middle of the test run are shown for the aggregated and disaggregated cases.
	As can be seen, embedding computation and prefill run sequentially in the
	aggregated case, whereas in the disaggregated case the added communication can
	slightly increase TTFT under light load.

	\paragraph{Moderate workload.} In this case, request processing time is much
	longer than the time interval between request submissions. Many requests are
	processed at the same time, but the system is not yet saturated.
	
	In this case, disaggregation provides clear but still moderate performance
	benefits by running embedding computation in parallel with prefill. Note that
	benefits are visible only when encoding work overlaps with prefill of other
	requests.
	
\begin{figure}[t]
		\centering
		\begin{subfigure}[t]{0.45\textwidth}
			\centering
			\includegraphics[width=\textwidth]{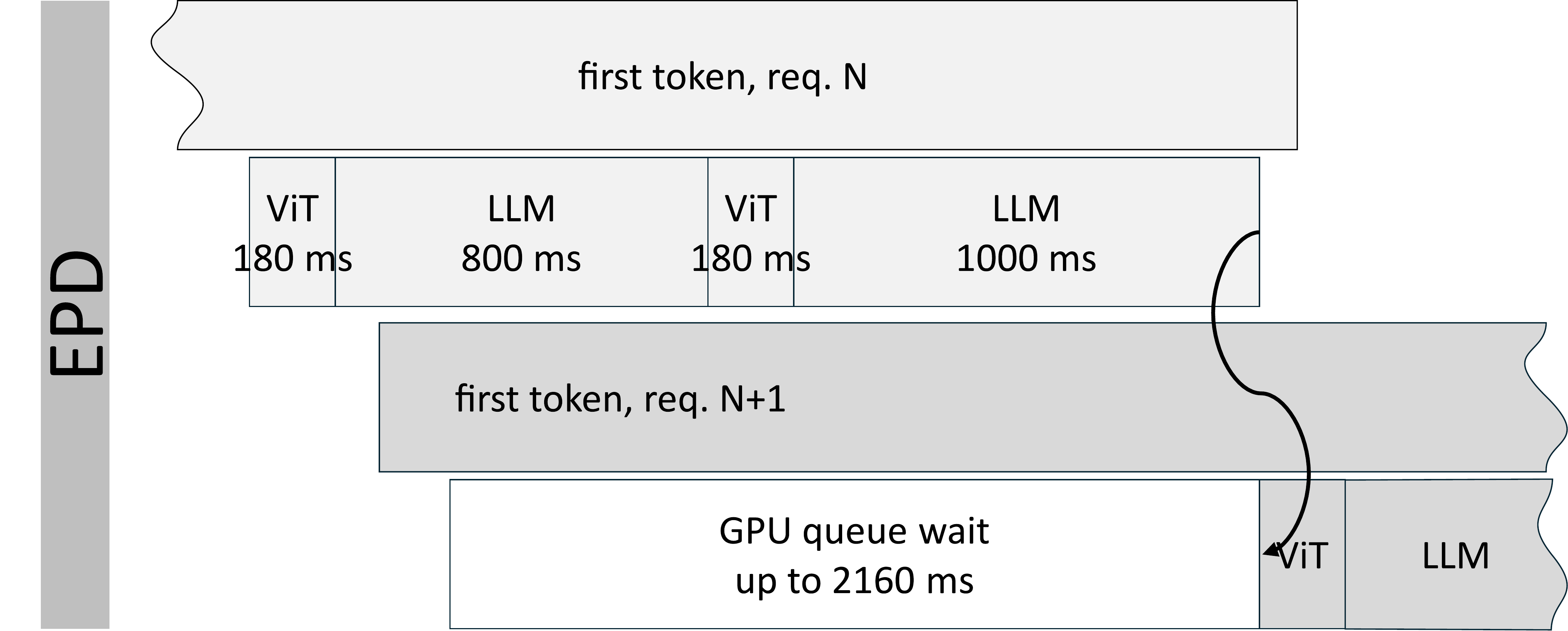}
			\vspace{0.2em}
			\caption{Aggregated case, EPD worker.}
		\end{subfigure}
		\hfill
		\begin{subfigure}[t]{0.45\textwidth}
			\centering
			\includegraphics[width=\textwidth]{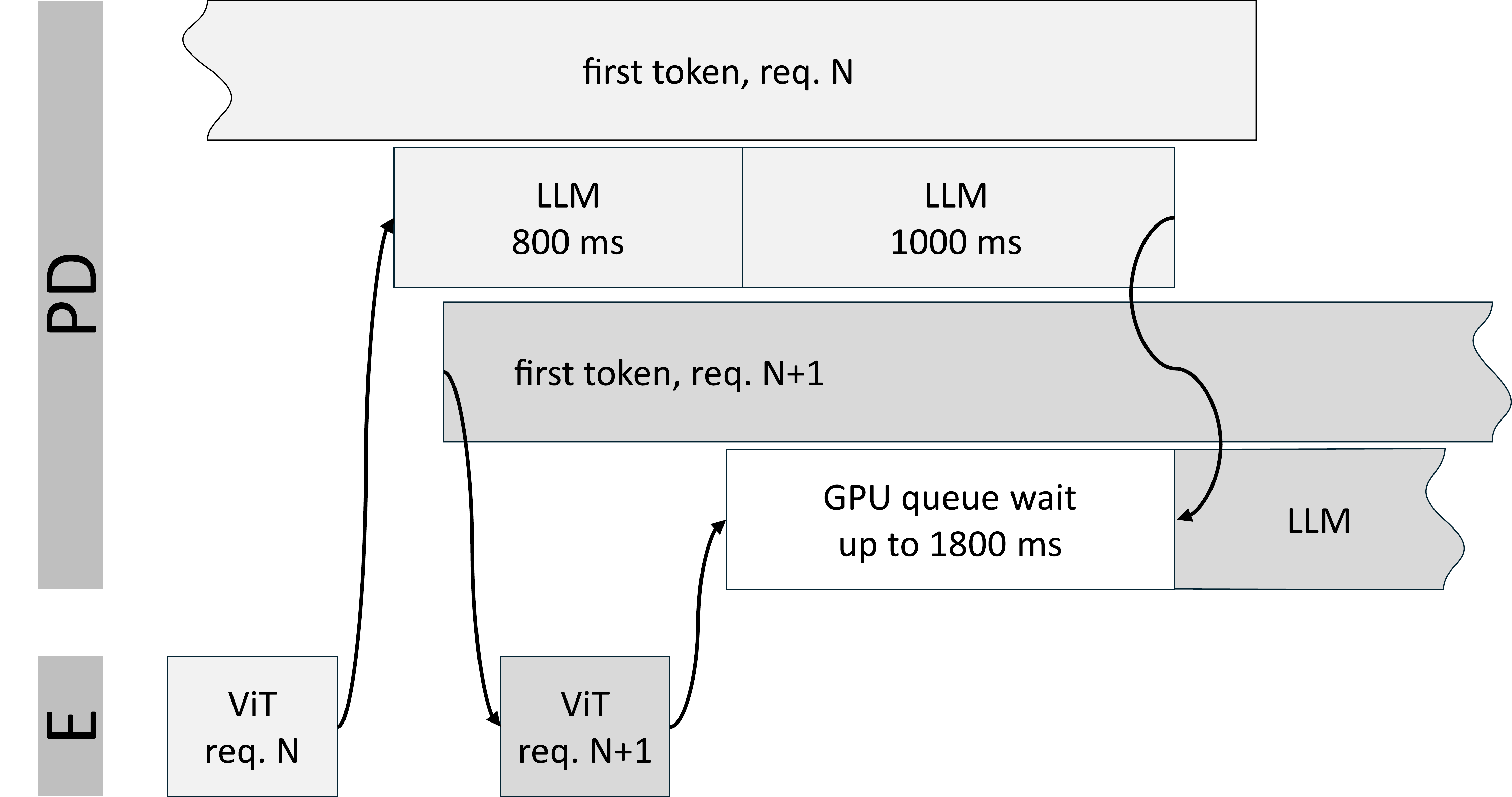}
			\vspace{0.2em}
			\caption{Disaggregated case, E and PD workers.}
		\end{subfigure}
		
		\caption{\textbf{Traces for aggregated EPD and disaggregated E/PD cases under moderate workload.} Notation is identical to Fig.~\ref{fig:light-workload-comparison}. Some long-duration events are truncated.}
		\label{fig:moderate-workload-comparison}
	\end{figure}

	Let us examine the test results in Fig.~\ref{fig:moderate-workload-comparison}.
	The figure shows a segment of the execution trace during steady-state execution.
	Request $N{+}1$ arrives while the mixed prefill/decode of earlier requests is
	still in progress.
	
	In the aggregated case, the ViT step waits until the previous request's prefill
	is completed, increasing TTFT. In the disaggregated case, the $N{+}1$ embedding
	computation runs in parallel with the ongoing prefill/decode, reducing TTFT.

	Let $T_E^{\text{low}}$ denote the embedding computation time on the low-end GPU
	(including communication overhead), $T_E^{\text{high}}$ the embedding
	computation time on the high-end GPU, and $T_P$ the prefill time. For requests
	that arrive during prefill and experience contention, the expected latency
	benefit of disaggregation can be approximated as
	
	\begin{equation}
		E[\text{benefit}] = T_E^{\text{high}} - \frac{\left(T_E^{\text{low}}\right)^2}{2\,T_P}
		\label{eq:expected-benefit}
	\end{equation}
	
	This quantity is positive as long as $T_E^{\text{low}} < \sqrt{2 \, T_P \, T_E^{\text{high}}}$.
	To build intuition, let us plug in some numbers. Suppose $T_P = 1000$~ms and
	$T_E^{\text{high}} = 180$~ms. Then the benefit is positive as long as
	\[
	T_E^{\text{low}} < \sqrt{2 \cdot 1000 \cdot 180}\;\text{ms} = 600~\text{ms},
	\]
	i.e., the low-end E worker can be up to roughly $3.3\times$ slower than the
	high-end GPU embedding time and still come out ahead on average for requests
	that arrive during prefill.
	
	However, this analysis applies only to requests that arrive during the prefill
	stage and experience contention. Requests that arrive during the decode stage do
	not benefit from disaggregation and may see slightly higher TTFT due to
	communication overhead.

	\paragraph{Heavy workload.} This case is somewhat similar to the moderate
	workload. In both, request processing time is much longer than the time interval
	between request submissions, and many requests are processed concurrently. The
	key difference is that under heavy load the system becomes saturated and a queue
	forms.

	Before discussing the impact of disaggregation on performance, we must address
	one important factor that drastically affects performance under heavy workload
	and must be eliminated to correctly assess the results: request preemption
	(see Appendix~\ref{app:preemption} for details).

	After eliminating request preemption, we can examine how disaggregation affects
	TTFT in this regime. Once vLLM reaches the specified concurrency limit,
	additional requests are placed in a queue, and queueing delay dominates TTFT.
	
	It is important to note that the TTFT reduction is not directly caused by
	parallel execution of ViT workloads. Rather, the primary mechanism is indirect:
	offloading ViT computation reduces queue buildup on the PD-worker, which in turn
	reduces queueing delay for subsequent requests.
	
\begin{figure}[t]
		\centering
		\begin{subfigure}[t]{0.49\textwidth}
			\centering
			\includegraphics[width=0.9\linewidth]{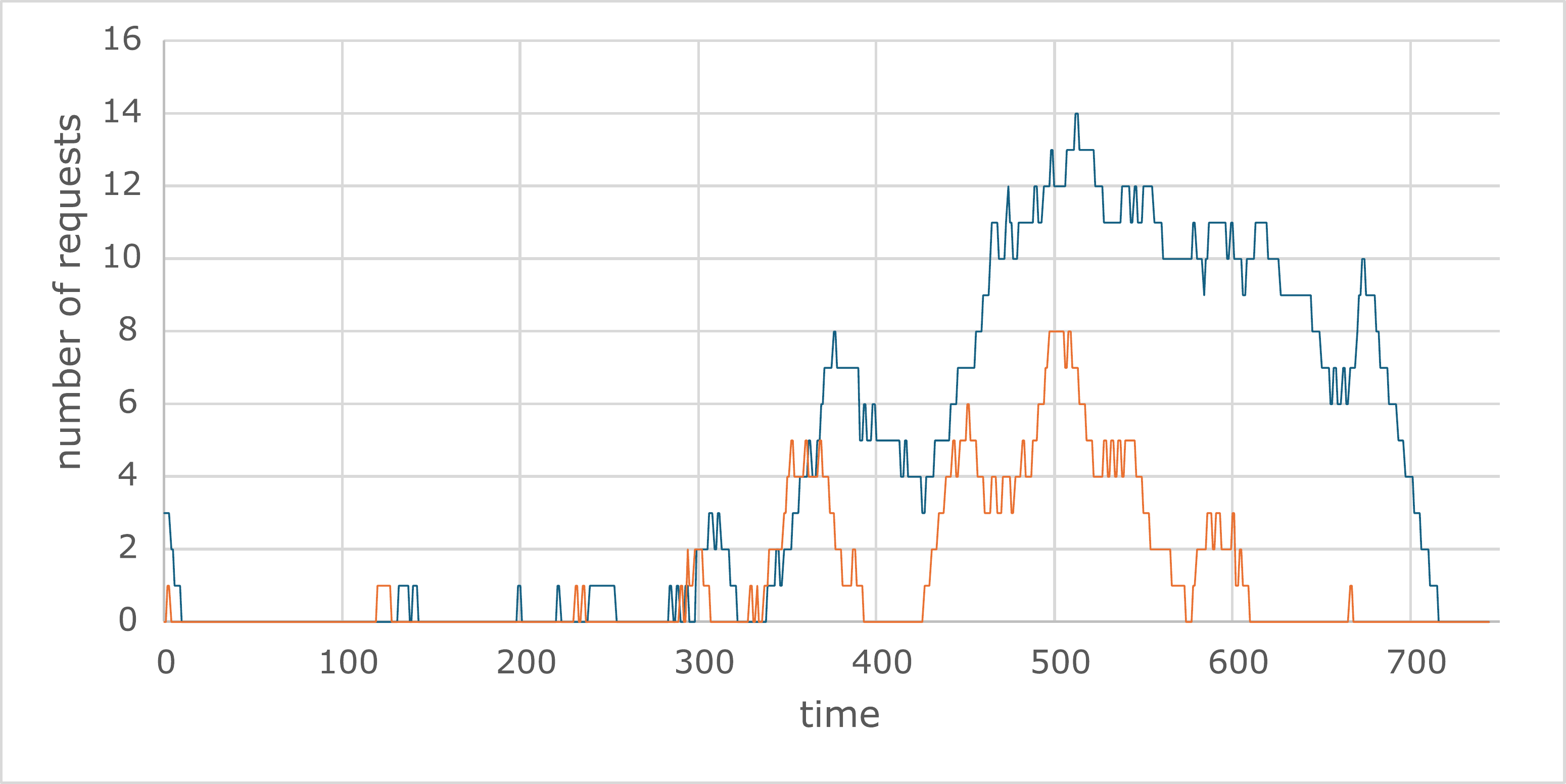}
			\caption{Queue length (number of requests) over time (seconds).}
			\label{fig:heavy-workload-queue}
		\end{subfigure}
		\hfill
		\begin{subfigure}[t]{0.49\textwidth}
			\centering
			\includegraphics[width=0.9\linewidth]{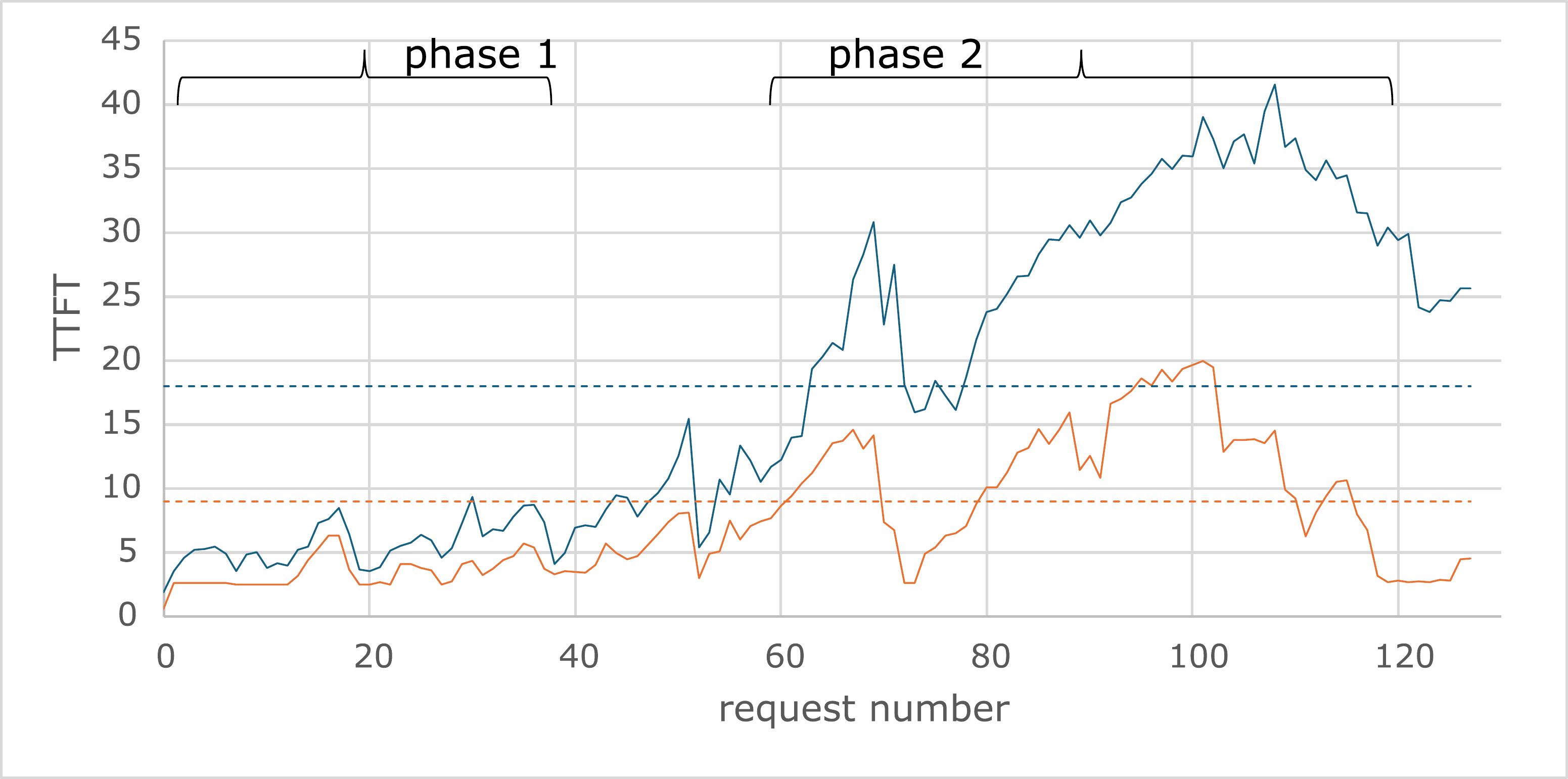}
			\caption{Per-request TTFT (solid) and median TTFT (dashed), in seconds; the regime transitions from moderate (phase~1) to heavy (phase~2).}
			\label{fig:heavy-workload-ttft}
		\end{subfigure}

		\caption{\textbf{Comparison of queue length and TTFT under heavy workload conditions.} Darker color (blue) denotes aggregated, while the lighter color (orange) disaggregated execution.}
		\label{fig:heavy-workload-comparison}
	\end{figure}

	Let us examine the actual queue length from one of the tests
	(Fig.~\ref{fig:heavy-workload-queue}). The values shown are from an actual test
	run and are given for illustrative purposes only; a detailed quantitative
	analysis is beyond the scope of this discussion.
	
	It is also instructive to examine how TTFT changes for each request during
	system warm-up and subsequent execution (Fig.~\ref{fig:heavy-workload-ttft}).
	This is the same run as the previous chart, and it shows the transition from the
	moderate to the heavy regime.

	\begin{figure}[t]
		\centering
		\begin{subfigure}[t]{\textwidth}
			\centering
			\includegraphics[width=0.42\textwidth]{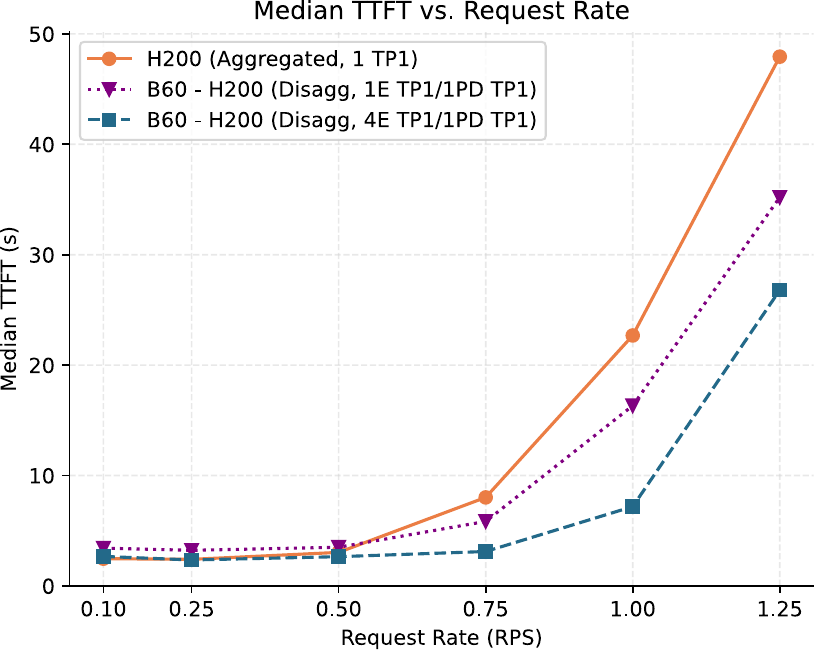}
			\hfill
			\includegraphics[width=0.42\textwidth]{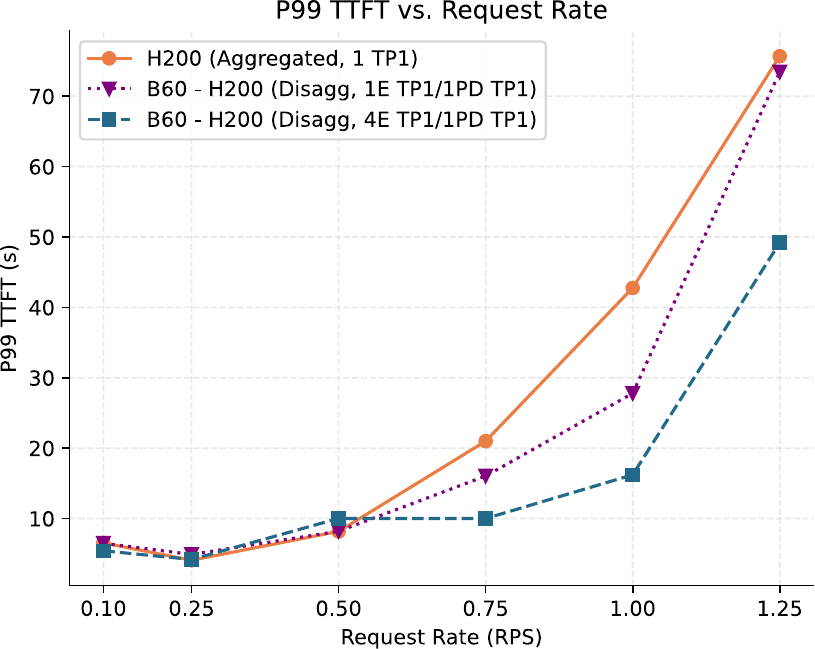}
			\caption{Single PD-worker configuration comparing an aggregated baseline with disaggregated deployments using one and four E-workers.}
			\label{fig:perf_charts_a}
		\end{subfigure}

		\vspace{0.8em}

		\begin{subfigure}[t]{\textwidth}
			\centering
			\includegraphics[width=0.42\textwidth]{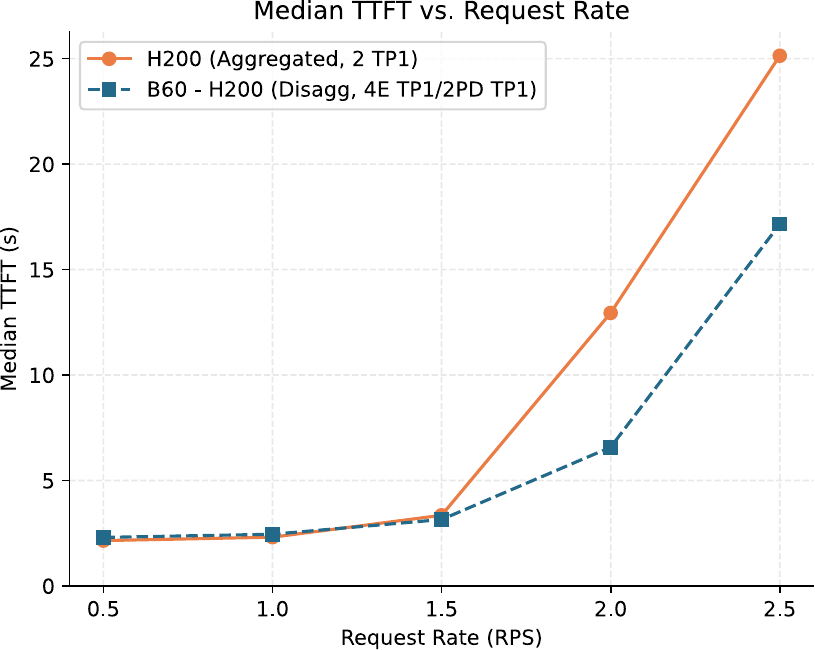}
			\hfill
			\includegraphics[width=0.42\textwidth]{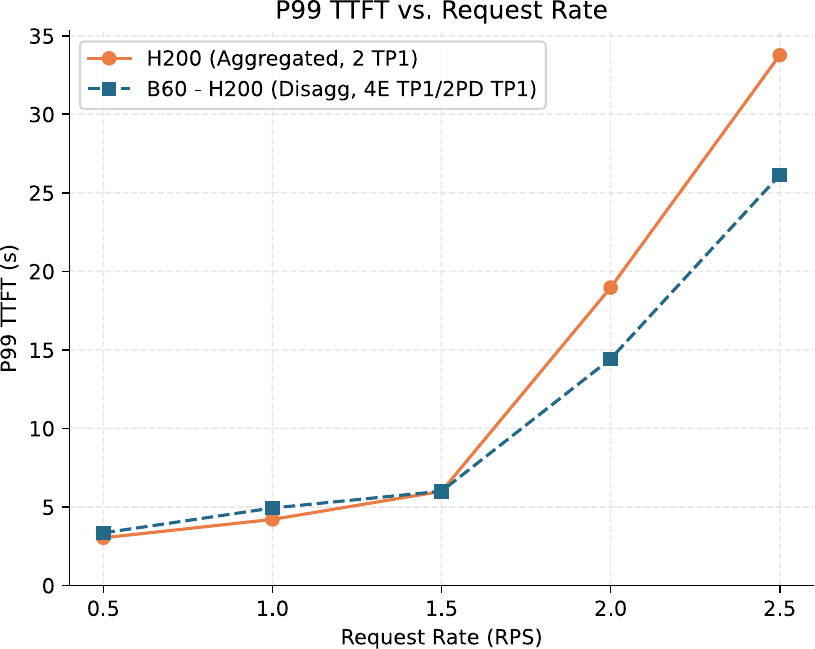}
			\caption{Dual PD-worker configuration comparing an aggregated baseline with a disaggregated deployment using four E-workers.}
			\label{fig:perf_charts_b}
		\end{subfigure}

		\caption{\textbf{TTFT performance of Qwen3-VL-32B-Instruct-FP8 under Dynamo E/PD disaggregation.} Aggregated deployments use NVIDIA H200 GPUs, while disaggregated heterogeneous deployments use Intel Arc Pro B60 GPUs for E-workers and NVIDIA H200 GPUs for PD-workers.}
		\label{fig:perf_charts}
	\end{figure}

	\subsection{Performance Charts}
	\label{sec:perf_charts}

	The workload-based analysis in Section~\ref{sec:ttft} identified three operating
	regimes for multimodal serving systems: light, moderate, and heavy workloads. To
	further study the transition between these regimes, we sweep the request rate and
	measure TTFT.
	
	Our performance evaluation uses the Qwen3-VL-32B-Instruct model, a dense
	multimodal LLM running in FP8 precision. Each request consists of 128 input
	tokens and 256 output tokens, and includes 20 images at resolution
	$854\times480$.
	
	Fig.~\ref{fig:perf_charts_a} evaluates a single PD-worker configuration and
	compares three deployment modes: an aggregated EPD worker, a disaggregated
	configuration with one E-worker and one PD-worker, and a disaggregated
	configuration with four E-workers and one PD-worker.
	
	As request rate increases, the aggregated configuration develops rapidly growing
	tail latency and queue buildup, while both disaggregated configurations maintain
	substantially lower TTFT. The four-E-worker configuration sustains the highest
	request rates before degradation.
	
	At the highest evaluated request rates, the aggregated configuration exhibits
	severe TTFT growth characteristic of the heavy workload behavior described
	earlier, while the disaggregated configurations degrade more gracefully.
	
	To mitigate the severe TTFT growth observed in the single-PD configuration,
	Fig.~\ref{fig:perf_charts_b} repeats the same experiment using two PD-workers and
	four E-workers. In this setting, the disaggregated deployment sustains higher
	throughput before the onset of queue-driven latency growth. Across both configurations,
	the results show a consistent trend: E/PD disaggregation does not primarily reduce TTFT
	under light load, but significantly improves scalability by shifting the onset of
	heavy-workload latency growth to higher request rates.
	
	\section{Conclusion}
	\label{sec:conclusion}
	
	We presented a heterogeneous E/PD-disaggregated serving architecture within the
	Dynamo framework for multimodal LLM inference. By separating visual encoding from
	prefill and decode, the design enables cost-efficient deployments that place
	vision encoding on lower-cost accelerators while keeping prefill and decode on
	high-performance GPUs.
	
	Benefits are workload-dependent. Under light load, disaggregation provides little
	gain and may slightly increase TTFT due to communication overhead. Under moderate
	load, TTFT improves via overlap of encoding with prefill. Under heavy load, the
	primary benefit is indirect: offloading encoding reduces queue buildup on the
	PD-worker and delays the onset of queue-driven latency growth, improving overall
	scalability.

	\section*{Acknowledgments}
	The authors would like to thank Sandeep Maddipatla for his valuable feedback and helpful suggestions.

	\appendix

	\section{Request preemption under KV cache pressure}
	\label{app:preemption}

	This appendix expands on the request preemption phenomenon briefly mentioned in the heavy workload analysis (Section~\ref{sec:ttft}). Although preemption is not specific to E/PD disaggregation, it must be controlled before any meaningful comparison between aggregated and disaggregated execution can be made under heavy load.

	When the number of concurrently running requests is large enough, vLLM runs out of free KV cache blocks and must preempt one of the running requests to continue decoding the rest. The preempted request is placed in the waiting queue and all its KV cache blocks are freed.

	This leads to severe performance degradation for the preempted request in particular and also increases overall system workload, because all KV cache entries must be recomputed when the request is scheduled back for execution. Specifically, all prefill tokens must be reprocessed in full, effectively doubling the prefill workload. Previously generated decode tokens must also have their KV cache values recomputed, though this is done in a single LLM step and represents significantly less work than the original token-by-token decode. In the worst case, a request may be preempted multiple times, further multiplying the prefill recomputation cost.

	The simplest indication of preemption is KV cache usage: if it reaches and stays close to 100\,\%, there is a high probability that preemption is occurring and performance is significantly degraded. To mitigate this, the \texttt{--max-num-seqs} parameter can be used to limit the number of concurrently running requests in vLLM. While a sufficiently conservative value makes preemption unlikely, it cannot be ruled out entirely because per-request KV cache consumption varies at runtime. The appropriate value can be determined experimentally and depends on model size, prompt length, and image sizes.

	\bibliographystyle{ieeetr}
	\bibliography{references}
	
\end{document}